\documentclass[pre,twocolumn,superscriptaddress,amsmath,amssymb,floatfix]{revtex4-2}
\usepackage{graphicx}
\usepackage{bm}
\usepackage{booktabs}
\usepackage[colorlinks=true,linkcolor=blue,citecolor=blue,urlcolor=blue]{hyperref}
\newcommand{\tl}[1]{\tilde{#1}}
\newcommand{\dd}{\mathrm{d}}
\newcommand{\nuex}{\nu_{\rm ex}}

\begin{document}

\title{Friction changes the temperature partition in a liquid with nonreciprocal forces and reveals the memory of interspecies energy exchange}

\author{C. Rey}
\email[Contact author: ]{carlos.rey@usc.es}
\affiliation{Department of Particle Physics, Faculty of Physics, University of Santiago de Compostela, 15782 Santiago de Compostela, Spain}

\date{\today}

\begin{abstract}
In a binary mixture in which the interspecies action is not equal to the reaction, $F_{A\leftarrow B} = (1+\Delta)F$ and $F_{B\leftarrow A} = -(1-\Delta)F$, the two species reach different kinetic temperatures, in the ratio $(1+\Delta)/(1-\Delta)$ predicted by Ivlev and co-workers. Using molecular dynamics of a three-dimensional Lennard-Jones liquid, we show that friction with the surrounding medium, previously regarded as irrelevant for this ratio, reduces it measurably already for a weak bath [$-(1.29\pm0.01)\%$] and drastically for a strong one (from $1.857$ to $1.207$). The mechanism is exact: in the description with pseudomasses, a common bath is equivalent to two baths at different temperatures, and the correction is the heat flow between them. A two-temperature model with a single parameter, the interspecies energy-exchange rate $\nuex$, describes the ratio over more than two decades of friction with an error below $1.3\%$, and obeys an exact sum rule that all simulations satisfy. The rate, measured independently in relaxations without a bath, depends on the nonreciprocity as $\nuex(\Delta)/\nuex(0) = 1-(1.78\pm0.11)\Delta^2$: the kinematic factor $1-\Delta^2$ of collisions between pseudomasses, plus a contribution from the attraction that disappears for the purely repulsive WCA potential. Finally, the exchange has memory: free relaxation has a slow tail, characteristic of the dense liquid and present with and without attraction, which the steady state sees only when the bath is weak. A two-scale model, in which the bath erases the slow part of the memory kernel but not the collisional one, describes the steady-state $\nuex$ between $\gamma = 0.1$ and $3$ in three liquids with a single parameter, and places the crossover at about the same friction, $\gamma\approx0.3$--0.4, in all of them.
\end{abstract}

\maketitle

\section{Introduction}

Effective interactions between mesoscopic particles need not obey Newton's third law when they are mediated by a nonequilibrium environment: charged grains in a plasma with an ion flow, whose wakes make the interaction between grains nonreciprocal~\cite{Schweigert1996,Fortov2005,MorfillIvlev2009}, colloids in a flowing solvent~\cite{Dzubiella2003,Hayashi2006}, or chemically active colloids that interact through the concentration fields they produce~\cite{Soto2014,AgudoCanalejo2019}; see Refs.~\cite{Ivlev2015,Fruchart2025} for overviews. In recent years nonreciprocity has become a central topic in nonequilibrium statistical physics, with consequences ranging from new phase transitions and pattern formation~\cite{Fruchart2021,Saha2020,You2020,Brauns2024}, and the question of whether nonreciprocity survives coarse graining~\cite{Dinelli2023}, to heat transfer at the nanoscale~\cite{LoosKlapp2020,Loos2023}.

Ivlev and co-workers~\cite{Ivlev2015} showed that, when the nonreciprocity between two species is a constant $\Delta$ independent of distance, the system admits an exact Hamiltonian description in terms of \emph{pseudomasses}, and that in the isolated system the two species reach an equilibrium with different kinetic temperatures, in the ratio
\begin{equation}
\frac{T_A}{T_B} = \frac{1+\Delta}{1-\Delta}.
\label{eq:ivlev}
\end{equation}
This result has been verified in two-dimensional complex plasmas and is the starting point of studies of phase separation and glassy dynamics in nonreciprocal mixtures~\cite{Kryuchkov2018,Lin2018,Du2019}. In almost all real systems, however, the particles are immersed in a medium that damps and agitates them: a neutral gas in complex plasmas, a solvent for colloids. Ivlev and co-workers added the friction term to their theory and concluded that, although the temperatures then reach a steady state, their ratio remains practically unchanged~\cite{Ivlev2015}. For complex plasmas, where the neutral gas is dilute and the short-time dynamics is almost undamped, this is a reasonable approximation; it need not be for colloids in a solvent or for plasmas at higher pressure. For two particles in a trap, Vaulina and co-workers~\cite{Vaulina2015,Vaulina2017} solved the problem exactly and found that the temperature partition depends on the ratio of the friction to the oscillation frequency of the pair. A liquid has no such eigenfrequency, and we are not aware of any measurement of how the ratio depends on friction.

Here we perform that measurement in a dense three-dimensional Lennard-Jones liquid with a Langevin bath, and find that friction does change the ratio, measurably even when the relaxation time of the bath is some fifty times longer than that of the interspecies energy exchange. We show that the effect has an exact origin (in the pseudomass description, a common bath is a pair of baths at different temperatures) and that a two-temperature model with a single parameter, the interspecies energy-exchange rate $\nuex$, describes it quantitatively. We measure $\nuex$ in two independent ways, study how it depends on the nonreciprocity, on the density, and on the attractive part of the potential, and find that the interspecies energy exchange has memory: free relaxation and the steady state with a bath see different rates, and the difference depends on the strength of the bath in a way that a simple model with two time scales describes. Temperature relaxation between species with memory has been studied in strongly coupled plasmas~\cite{Silvestri2021,Welch2025}; here the nonreciprocity provides a steady state with which to measure it directly.

\section{Model and method}
\label{sec:model}

\subsection{Pseudo-Hamiltonian}

We consider $N$ particles of mass $m$, half of species A and half of species B, interacting through a pair potential $u(r)$. Intraspecies forces are those of $u$; between species, the force that B exerts on A is multiplied by $1+\Delta$ and the force that A exerts on B by $1-\Delta$. Dividing the equations of motion of the A particles by $\lambda_A = 1+\Delta$ and those of the B particles by $\lambda_B = 1-\Delta$, one obtains Newton's equations for a \emph{reciprocal} system with masses $\tl m_a = m/\lambda_a$ and potentials $\tl u_{AA} = u/\lambda_A$, $\tl u_{BB} = u/\lambda_B$, and $\tl u_{AB} = u$~\cite{Ivlev2015}. The trajectories are the same; only the way of writing them changes. The pseudo-Hamiltonian
\begin{equation}
\tl H = \frac{K_A}{1+\Delta} + \frac{K_B}{1-\Delta} + \frac{U_{AA}}{1+\Delta} + \frac{U_{BB}}{1-\Delta} + U_{AB}
\end{equation}
is conserved, and in the equilibrium of the isolated system the two species have the same \emph{pseudotemperature} $\tl T_a = T_a/\lambda_a$, which gives Eq.~\eqref{eq:ivlev}.

\subsection{A common bath is two baths in disguise}

We add a common Langevin bath at temperature $T_b$, $m\dot{\bm v}_i = \bm F_i - m\gamma\bm v_i + \sqrt{2m\gamma k_BT_b}\,\bm\xi_i(t)$. On dividing by $\lambda_a$, the friction keeps its coefficient $\gamma$ for the pseudomass, but the noise becomes that of a bath at temperature
\begin{equation}
\tl T^{\,b}_A = \frac{T_b}{1+\Delta},\qquad \tl T^{\,b}_B = \frac{T_b}{1-\Delta}.
\label{eq:twobaths}
\end{equation}
The pseudomass system is in contact with two baths at different temperatures, and a heat flow circulates through it from the bath of B to that of A. This flow is what drives the ratio away from Ivlev's value. If, instead, each species is given its own bath at $T^b_a = \lambda_aT_0$, both baths of the pseudomass system are at $T_0$, the system is in exact canonical equilibrium, and the ratio is Ivlev's for any $\gamma$; this is the pseudoequilibrium condition of Loos and co-workers~\cite{LoosKlapp2020,Loos2023}. We use it as a control. With a common bath, on the other hand, the pseudomass system belongs to the class of mixtures of particles coupled to thermostats at different temperatures, studied as models of active-passive mixtures, which can demix when the temperature contrast is large~\cite{Grosberg2015,Weber2016,Smrek2017,Ilker2020}; here the contrast is fixed by $\Delta$ and the coupling to the thermostats by $\gamma$.

The pseudoenergy balance in the steady state, $\sum_a N_a(\tl T^{\,b}_a - \tl T_a) = 0$, yields an exact, model-independent \emph{sum rule}:
\begin{equation}
(1-\Delta)\,T_A + (1+\Delta)\,T_B = 2T_b .
\label{eq:sum}
\end{equation}
The power injected by the nonreciprocal forces, equal to the heat released to the medium, is $P/N = \tfrac32\gamma\Delta k_B(T_A-T_B)\ge0$.

\subsection{Two-temperature model}

We describe each species by its pseudotemperature and assume that each relaxes toward its bath with rate $2\gamma$ (exact) and that the two exchange pseudoenergy at a rate proportional to their difference, with rate $\nuex$:
\begin{subequations}
\label{eq:model}
\begin{align}
\frac{\dd\tl T_A}{\dd t} &= 2\gamma(\tl T^{\,b}_A - \tl T_A) - \nuex(\tl T_A - \tl T_B),\\
\frac{\dd\tl T_B}{\dd t} &= 2\gamma(\tl T^{\,b}_B - \tl T_B) + \nuex(\tl T_A - \tl T_B).
\end{align}
\end{subequations}
The sum relaxes to the sum rule~\eqref{eq:sum}; the difference $\delta = \tl T_A-\tl T_B$ relaxes with rate $2(\gamma+\nuex)$ to a fraction $x = \gamma/(\gamma+\nuex)$ of the difference between the baths. Going back to real temperatures,
\begin{equation}
\frac{T_A}{T_B} = \frac{1+\Delta}{1-\Delta}\cdot\frac{1-\Delta x}{1+\Delta x},
\label{eq:ratio}
\end{equation}
with $T_A = T_b(1-\Delta x)/(1-\Delta)$ and $T_B = T_b(1+\Delta x)/(1+\Delta)$. For $x\to0$ ($\gamma\ll\nuex$) Ivlev's result is recovered, with a relative correction $-2\Delta\gamma/\nuex$; for $x\to1$ both species are at $T_b$. The model can be inverted to obtain $\nuex$ from a measured ratio: $x = (r-R)/[\Delta(r+R)]$, with $R = T_A/T_B$ and $r = (1+\Delta)/(1-\Delta)$, and $\nuex = \gamma(1-x)/x$.

Without a bath, $\delta$ decays as $e^{-2\nuex t}$ in the model. If the measured relaxation $\varphi(t) = \delta(t)/\delta(0)$ is not exponential, the generalization with memory, $\dot\delta = 2\gamma(\delta^b-\delta) - 2\int_0^tM(t-s)\delta(s)\,\dd s$, shows that the rate governing the steady state is $\hat M(0) = 1/(2\tau_{\rm int})$, with $\tau_{\rm int} = \int_0^\infty\varphi(t)\,\dd t$, provided the kernel $M$ does not depend on the bath. We therefore define the relaxation rate as $\nuex = 1/(2\tau_{\rm int})$, with the integral cut off at a time $t_c$.

\subsection{Simulations}

We use $N = 2048$ particles ($N = 6912$ to check finite-size effects) with $m = 1$ and the Lennard-Jones (LJ) potential, $\varepsilon = \sigma = 1$ for all pairs, truncated at $r_c = 5\sigma$, or its repulsive Weeks-Chandler-Andersen (WCA) part~\cite{WCA1971}. Unless stated otherwise, $\rho = 0.8$ and $T_b = 1.2$, a dense liquid (the LJ critical point is at $T_c\approx1.3$~\cite{Johnson1993}). We integrate with the BAOAB scheme of Leimkuhler and Matthews~\cite{Leimkuhler2013}, which reduces to velocity Verlet for $\gamma = 0$, with $\Delta t = 10^{-4}$ ($10^{-3}$ in the longest runs, after checking that it gives the same results) and neighbor lists~\cite{AllenTildesley2017}. Steady states have between 250 and 30\,000 time units of production, and their errors are obtained from 10 or 20 blocks~\cite{Flyvbjerg1989}, computing the ratio and the sum rule block by block. In the relaxations we equilibrate the system with a bath, rescale the velocities to impose an initial ratio $T_A/T_B$ on either side of the equilibrium one, remove the bath, and follow $\delta(t)$ during a cycle of 2 to 6 time units; each relaxation averages between 80 and 2000 cycles. The integrated time is estimated as the ratio of the cycle averages of the integral and of the initial value, with its error from the delta method using the spread between cycles, and ratios between cutoffs have jackknife errors. Independent runs or relaxations of the same state are combined with the weighted mean, and we inflate the error by $\sqrt{\chi^2/(n-1)}$ when their scatter exceeds the expected one. In the isolated system the temperature ratio is $1.8580\pm0.0002$ for $\Delta = 0.3$ (three runs, with $\Delta t = 10^{-4}$, $10^{-3}$, and $5\times10^{-4}$), versus $1.8577$ expected: Ivlev's value, $1.8571$, corrected for the three degrees of freedom removed by the conservation of the total pseudomomentum, which are shared between the species in proportion to their pseudomasses. The pseudo-Hamiltonian is conserved five orders of magnitude better than the energy. The simulation inputs and outputs, the source code, and the analysis scripts are openly available~\cite{ReyData2026}.

\section{Temperature ratio with friction}
\label{sec:ratio}

\begin{figure}
\includegraphics[width=\columnwidth]{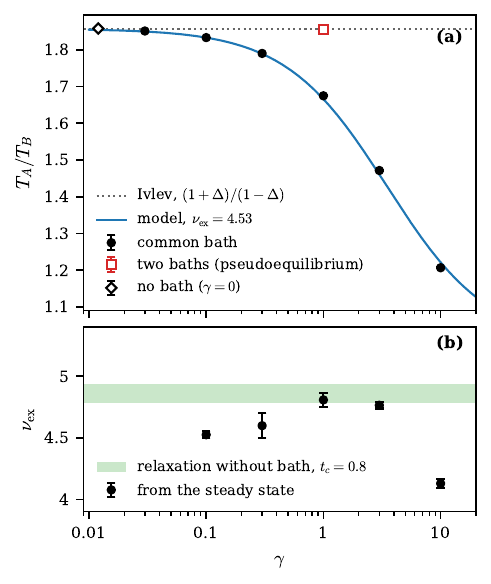}
\caption{(a) Temperature ratio versus friction for $\Delta = 0.3$ and a common bath. Solid line: the two-temperature model with $\nuex = 4.53$, fixed at $\gamma = 0.1$; dotted line: Ivlev's value. The square is the control with two baths in the pseudoequilibrium proportion, and the diamond, the isolated system. (b) $\nuex$ deduced from each steady state with Eq.~\eqref{eq:ratio}; the band is the relaxation without a bath cut off at $t_c = 0.8$.}
\label{fig:sweep}
\end{figure}

Table~\ref{tab:sweep} and Fig.~\ref{fig:sweep} summarize the main result. For $\Delta = 0.3$, the ratio decreases continuously from Ivlev's value as $\gamma$ increases: by $(1.29\pm0.01)\%$ for $\gamma = 0.1$, when the bath relaxation time, $1/2\gamma = 5$, is some fifty times that of the interspecies exchange, $1/2\nuex\approx0.1$, and down to $1.207$ for $\gamma = 10$. For $\gamma = 0.1$ and $\Delta = 0.1$, $0.2$, and $0.3$ the deviation is proportional to $\Delta$, as predicted by the correction $-2\Delta x$, and the three values give the same $x = 0.0215\pm0.0015$ ($\chi^2 = 0.17$ for 2 degrees of freedom), i.e., $\nuex = 4.5\pm0.3$.

\begin{table*}
\caption{Temperature ratio with a common bath, $\Delta = 0.3$, $\rho = 0.8$, $T_b = 1.2$. The model uses $\nuex = 4.53$, fixed at $\gamma = 0.1$, where the row combines two long runs ($t = 4000$ with $\Delta t = 10^{-4}$ and $t = 30\,000$ with $\Delta t = 10^{-3}$, which give $\nuex = 4.54\pm0.09$ and $4.52\pm0.03$). For $\gamma = 0$, three runs of the isolated system; the model value includes the correction for the conserved total pseudomomentum (Sec.~\ref{sec:model}). The last column is the $\nuex$ deduced from each steady state with Eq.~\eqref{eq:ratio}.}
\label{tab:sweep}
\begin{ruledtabular}
\begin{tabular}{cccccc}
$\gamma$ & $T_A$ & $T_B$ & $T_A/T_B$ & Model & $\nuex$ \\
\colrule
0 & --- & --- & $1.8580(2)$ & $1.8577$ & --- \\
0.03 & $1.7098(49)$ & $0.9237(27)$ & $1.8512(18)$ & $1.8498$ & $5.6\pm1.7$ \\
0.1 & $1.7030(5)$ & $0.9289(3)$ & $1.8332(2)$ & $1.8332$ & $4.53\pm0.03$ \\
0.3 & $1.6881(19)$ & $0.9430(12)$ & $1.7901(13)$ & $1.7891$ & $4.60\pm0.10$ \\
1 & $1.6258(18)$ & $0.9708(8)$ & $1.6747(17)$ & $1.6658$ & $4.81\pm0.06$ \\
3 & $1.5145(8)$ & $1.0293(7)$ & $1.4713(12)$ & $1.4604$ & $4.76\pm0.03$ \\
10 & $1.3495(10)$ & $1.1184(6)$ & $1.2066(13)$ & $1.2213$ & $4.13\pm0.03$ \\
\colrule
1, two baths & $1.5569(18)$ & $0.8390(10)$ & $1.8556(14)$ & $1.8571$ & --- \\
\end{tabular}
\end{ruledtabular}
\end{table*}

With $\nuex$ fixed at a single point, the model~\eqref{eq:ratio} predicts without free parameters the ratio between $\gamma = 0.03$ and $10$, more than two decades, with an error below $1.3\%$; up to $\gamma = 0.3$ it agrees within the statistical error. The sum rule~\eqref{eq:sum} is satisfied in all runs with a common bath, with deviations that show no trend with $\gamma$ [e.g., $2.3986(8)$, $2.4006(9)$, $2.4002(7)$, and $2.3995(6)$ in four runs with $\gamma = 10$]. With two baths in the pseudoequilibrium proportion the ratio returns to Ivlev's value ($1.8556\pm0.0014$ for $\gamma = 1$, versus $1.675$ with a common bath): the whole correction is the heat flow between the two disguised baths. Neither the time step (with $\Delta t/2$ the ratio changes by $0.0001$, and the two runs with $\gamma = 0.1$, with $\Delta t = 10^{-4}$ and $10^{-3}$, agree within $0.1\sigma$), the random seed, nor the system size ($N = 6912$, differences below $0.15\%$) has any influence.

From $\gamma = 1$ on, the errors are small enough to reveal deviations of a few tenths: the deduced $\nuex$ is not exactly constant. It rises by about $5\%$ toward $\gamma\approx1$--3 and drops by $13\%$ at $\gamma = 10$. Both deviations are physical, and we explain them in Secs.~\ref{sec:nuex} and~\ref{sec:memory}.

\section{The exchange rate}
\label{sec:nuex}

\subsection{Two independent measurements}

Relaxation without a bath measures $\nuex$ without going through the steady state, and also for $\Delta = 0$, where the steady state carries no information. We compare different $\Delta$ with a common cutoff, $t_c = 0.8$, available in all our relaxations; the cutoff $t_c = 1$ used in Sec.~\ref{sec:memory} to isolate the collisional part gives values about $2\%$ lower, nearly the same for all $\Delta$, so that it does not change the ratios between them. With $t_c = 0.8$, the relaxations give $4.86\pm0.08$ ($\Delta = 0.3$), $5.31\pm0.14$ ($0.2$), and $5.58\pm0.05$ ($0.1$), and the steady states with $\gamma = 1$ give $4.81\pm0.06$, $5.32\pm0.10$, and $5.42\pm0.19$: two measurements with nothing in common (one without a bath and transient, the other with a bath and stationary) agree within $1\sigma$. In LJ at $\rho = 0.8$ the collisional rate does not depend on the sign of the perturbation (in the long relaxations of Sec.~\ref{sec:memory}, $4.913\pm0.015$ and $4.915\pm0.032$ with $t_c = 0.8$, starting below and above the equilibrium ratio) or on temperature between $T = 1.0$ and $1.6$, and shows no finite-size effect; the slow part of the relaxation does depend somewhat on the sign (Sec.~\ref{sec:memory}).

\subsection{Dependence on the nonreciprocity}

\begin{figure}
\includegraphics[width=\columnwidth]{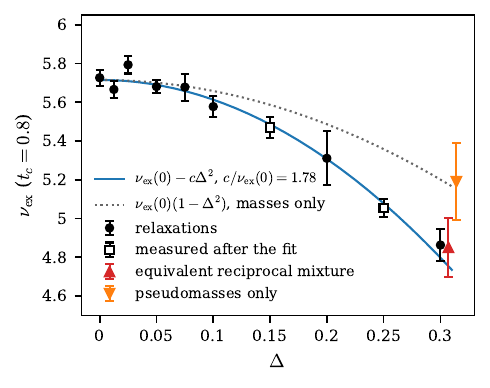}
\caption{$\nuex$ versus nonreciprocity, from 57 relaxations without a bath combined for each $\Delta$. Solid line: the fit $\nuex(0) - c\Delta^2$; dotted line: only the kinematic factor of the pseudomasses, $\nuex(0)(1-\Delta^2)$. Open squares were measured after the fit. Triangles (slightly shifted in $\Delta$): the equivalent reciprocal mixture at $\Delta = 0.3$ and the mixture with only the pseudomasses.}
\label{fig:nuex}
\end{figure}

With 57 independent relaxations between $\Delta = 0$ and $0.3$ (Fig.~\ref{fig:nuex}), $\nuex$ decreases with $\Delta$. Since the system is invariant under exchange of species together with $\Delta\to-\Delta$, $\nuex$ is an even function, and the fit $\nuex(\Delta) = \nuex(0) - c\Delta^2$ gives $\nuex(0) = 5.715\pm0.018$ and $c = 10.2\pm0.6$ ($\chi^2 = 6.4$ for 8 degrees of freedom); a $\Delta^4$ term does not improve the fit. The values $\Delta = 0.15$ and $0.25$ were measured after fitting the parabola, and lie on it within $0.3\sigma$ and $0.5\sigma$. In relative form,
\begin{equation}
\frac{\nuex(\Delta)}{\nuex(0)} = 1 - (1.78\pm0.11)\,\Delta^2 .
\end{equation}

The pseudo-Hamiltonian makes it possible to separate the origin of this dependence. The system with $\Delta = 0.3$ is a reciprocal mixture with masses $m/1.3$ and $m/0.7$ and energies $\varepsilon_{AA} = 1/1.3$, $\varepsilon_{BB} = 1/0.7$. Simulated directly as such, it gives $\nuex = 4.85\pm0.15$, the same as the nonreciprocal system ($4.86$), and with only the masses changed, $5.19\pm0.20$. The mass part has an exact kinematic interpretation: in a head-on elastic collision between the pseudomasses, the maximum fraction of energy transferred is $4\tl m_A\tl m_B/(\tl m_A+\tl m_B)^2 = 1-\Delta^2$, which predicts $5.20$. There remains an additional contribution, $\approx0.8\Delta^2$, from the different interaction energies.

\begin{figure}
\includegraphics[width=\columnwidth]{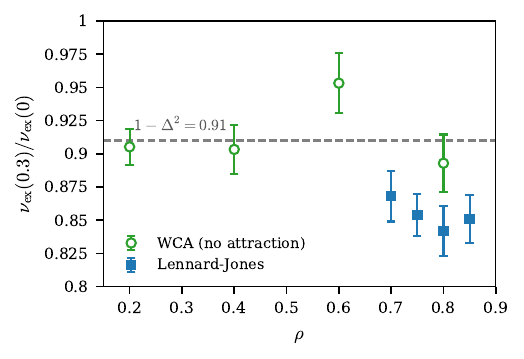}
\caption{Ratio $\nuex(\Delta = 0.3)/\nuex(\Delta = 0)$ versus density for the WCA potential, without attraction, and for Lennard-Jones in the liquid. The dashed line is the kinematic factor $1-\Delta^2$.}
\label{fig:wca}
\end{figure}

That contribution comes from the attraction. With the WCA potential, which has no attractive part, the ratio $\nuex(0.3)/\nuex(0)$ is $0.910\pm0.009$ between $\rho = 0.2$ and $0.8$ ($\chi^2 = 4.7$ for 3 degrees of freedom): exactly the kinematic factor $1-\Delta^2 = 0.91$. With LJ it is $0.85\pm0.01$ throughout the liquid, between $\rho = 0.70$ and $0.85$ (Fig.~\ref{fig:wca}). Splitting the pair potential at its minimum, as WCA do, separates the roles of its two parts: here we keep the repulsive core and remove the attraction, whereas in Ref.~\cite{Rey1998} the WCA splitting was used for the complementary choice, keeping the 12-6 LJ attractive tail and replacing the repulsive core by those of $m$-$n$ potentials of different softness, which showed that a soft core favors two-step melting in 13-particle clusters. With WCA, $\nuex$ grows with density faster than $\rho$, like the Enskog collision frequency, $\propto\rho\,g(\sigma)$: it is essentially a collision frequency. The two-temperature model with a single $\nuex$ describes the steady states with $\gamma = 0.3$, 1, and 3 at all densities.

\subsection{Strong friction}

For $\gamma = 10$ the steady-state $\nuex$ drops by 11--15\% with respect to $\gamma = 1$--3, by the same proportion for $\Delta = 0.1$, $0.2$, and $0.3$ ($0.85$, $0.85$, and $0.87$) and at all liquid densities. With $1/\gamma$ comparable to the duration of a collision, the bath slows down the very motions through which the species exchange energy, and the assumption that $\nuex$ is a property of the liquid, independent of the bath, ceases to hold.

\section{Memory of the energy exchange}
\label{sec:memory}

\subsection{A slow tail in the relaxation}

\begin{figure}
\includegraphics[width=\columnwidth]{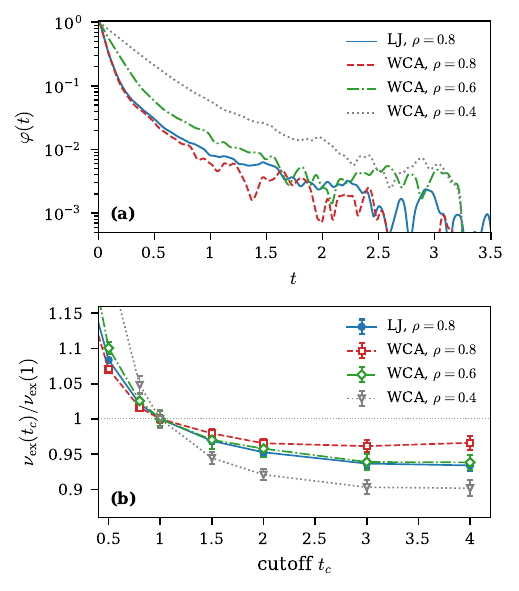}
\caption{Relaxation of $\tl T_A-\tl T_B$ without a bath, $\Delta = 0.3$. (a) Normalized curve, averaged over all relaxations of each system; at long times, a running average over $\Delta t = 0.05$. (b) $\nuex$ obtained with cutoff $t_c$, relative to the cutoff $t_c = 1$. The error bars in (b) ignore the correlation with the reference value; those in Table~\ref{tab:tail} include it.}
\label{fig:relaxation}
\end{figure}

The relaxation $\varphi(t)$ is not exponential (Fig.~\ref{fig:relaxation}). In the dense liquid it has a fast, collisional decay that takes it below $1\%$ at $t\approx1$, followed by a small but long tail that dies out around $t\approx2$--3. The tail lengthens the integrated time and lowers $\nuex$. To quantify it we use two cutoffs: $\nu_\infty\equiv\nuex(t_c = 1)$, the rate of the collisional part (about $2\%$ below the $t_c = 0.8$ value used in Sec.~\ref{sec:nuex}), and $\nu_0\equiv\nuex(t_c = 4)$, that of the full relaxation. With long relaxations (between 640 and 8960 cycles of $t = 4$ each; Table~\ref{tab:tail}), the tail lowers the rate by $6.7\pm0.8\%$ in LJ at $\rho = 0.8$ ($8\sigma$) and by $3.5\pm0.9\%$ in WCA at the same density ($4\sigma$). The tail therefore exists without attraction, although the attraction enlarges it ($2.7\sigma$). Nor is it caused by the nonreciprocity: for $\Delta = 0$ the LJ plateau lies $6.7\pm1.5\%$ below the $t_c = 0.8$ cutoff, versus $8.9\pm1.2\%$ for $\Delta = 0.3$, a nonsignificant difference. Nor by the periodic box: with $N = 6912$ the tail is the same as with $N = 2048$. At lower density the measure mixes two things: at $\rho = 0.6$ a similar tail remains ($6.2\pm0.9\%$), but at $\rho = 0.4$ the fast part has not yet finished at $t = 1$ [$\varphi(1) = 0.06$] and the drop reflects a slower relaxation as a whole, not a tail. A plausible interpretation of the tail is the rearrangement of the cage of neighbors, slower than collisions in the dense liquid and more cohesive with attraction.

\begin{table}
\caption{Long relaxations, $\Delta = 0.3$, $T = 1.2$. The drop due to the tail, $1-\nu_0/\nu_\infty$, is computed cycle by cycle with a jackknife error. Relaxations started below and above the equilibrium ratio are combined with the error inflated by $\sqrt{\chi^2/(n-1)}$. In LJ, 960 cycles with $\Delta t = 10^{-4}$ and 8000 with $10^{-3}$; at $\rho = 0.4$, two relaxations of 320 cycles.}
\label{tab:tail}
\begin{ruledtabular}
\begin{tabular}{lccccc}
System & Cycles & $\nu_\infty$ & $\nu_0$ & Drop (\%) & $\varphi(1)$ \\
\colrule
LJ, $\rho = 0.8$ & 8960 & $4.81(2)$ & $4.49(4)$ & $6.7(0.8)$ & $0.008$ \\
WCA, $\rho = 0.8$ & 3840 & $4.98(2)$ & $4.81(5)$ & $3.5(0.9)$ & $0.006$ \\
WCA, $\rho = 0.6$ & 1920 & $2.96(3)$ & $2.78(3)$ & $6.2(0.9)$ & $0.016$ \\
WCA, $\rho = 0.4$ & 640 & $1.61(2)$ & $1.45(2)$ & $9.8(1.0)$ & $0.058$ \\
\end{tabular}
\end{ruledtabular}
\end{table}

The tail depends somewhat on the sign of the perturbation. In LJ, the relaxations started with $T_A/T_B = 1.0$, below the equilibrium ratio, give $\nu_0 = 4.54\pm0.03$, and those started with $2.6$, above it, $4.35\pm0.06$ ($2.8\sigma$), while $\nu_\infty$ is the same ($4.81\pm0.02$ and $4.80\pm0.03$). The drop is larger when starting from above in the three WCA liquids as well, although not significantly in each, and in WCA the collisional rate is also 2--4\% faster from above (up to $3.9\sigma$ at $\rho = 0.6$). Our perturbations are not small, so this is a nonlinear effect. In Table~\ref{tab:tail} we combine both senses, with the error inflated by their scatter; interpolating linearly in the initial amplitude to zero gives, for LJ, $\nu_0 = 4.42\pm0.04$, an estimate of the linear-response value.

The steady state with $\gamma = 1$--3 does not see the tail: its $\nuex$ agrees with $\nu_\infty$, not with $\nu_0$, in the three liquids and at all LJ densities we have studied. This explains the rise of the deduced $\nuex$ between $\gamma = 0.3$ and $\gamma = 1$ in Table~\ref{tab:sweep}.

\subsection{The steady state with a weak bath}

If the bath erases the memory of the exchange within a time of order $1/\gamma$, the steady-state $\nuex$ must decrease from $\nu_\infty$ toward $\nu_0$ as the bath is weakened. We tested this in the three liquids with steady states between $\gamma = 0.1$ and $3$. For small $\gamma$ the ratio depends weakly on $\nuex$, so the runs are long (up to $t = 30\,000$) and several have independent replicas; the sum rule is satisfied in all of them, between $2.393$ and $2.404$ (Table~\ref{tab:memory}).

\begin{table}
\caption{$\nuex$ deduced from the steady states, $\Delta = 0.3$, $T_b = 1.2$. In parentheses, the number of runs combined (weighted mean of the ratio); ($^{*}$) error inflated by $\sqrt{\chi^2/(n-1)}$. Last row: the relaxation.}
\label{tab:memory}
\begin{ruledtabular}
\begin{tabular}{cccc}
$\gamma$ & LJ, $\rho = 0.8$ & WCA, $\rho = 0.8$ & WCA, $\rho = 0.6$ \\
\colrule
0.1 & $4.53(3)$ [2] & --- & --- \\
0.2 & $4.50(5)$ [2] & $4.78(5)$ [2] & $2.80(3)$ [1] \\
0.3 & $4.56(4)$ [4] & $4.82(3)$ [2] & $2.84(5)$ [2]$^{*}$ \\
0.4 & $4.64(4)$ [2] & --- & --- \\
0.5 & $4.70(4)$ [3]$^{*}$ & $4.92(3)$ [2] & $2.88(2)$ [1] \\
0.7 & $4.72(5)$ [1] & $4.98(3)$ [1] & --- \\
1 & $4.77(3)$ [2] & $4.97(2)$ [2] & $2.97(4)$ [1] \\
3 & $4.76(3)$ [1] & $4.96(4)$ [1] & $2.92(2)$ [1] \\
\colrule
$\nu_\infty$ / $\nu_0$ & $4.81$ / $4.49$ & $4.98$ / $4.81$ & $2.96$ / $2.78$ \\
\end{tabular}
\end{ruledtabular}
\end{table}

In the three liquids $\nuex$ increases with $\gamma$: between $\gamma = 0.2$ and $1$, by $0.28\pm0.06$ in LJ ($4.8\sigma$), $0.19\pm0.06$ in WCA at $\rho = 0.8$ ($3.3\sigma$), and $0.18\pm0.05$ in WCA at $\rho = 0.6$ ($3.6\sigma$). With the weakest bath it approaches the full relaxation (in LJ, $4.50\pm0.05$ and $4.53\pm0.03$ for $\gamma = 0.2$ and $0.1$, versus $\nu_0 = 4.49\pm0.04$), and for $\gamma\gtrsim1$ it agrees with the collisional rate. The memory model of Sec.~\ref{sec:model}, with a kernel independent of the bath, predicts the same $\hat M(0) = \nu_0$ for any $\gamma$. The rise shows that the bath modifies the kernel itself: by randomizing the velocities it erases the correlations that sustain the slow part of the exchange.

\subsection{A two-scale model}

\begin{figure}
\includegraphics[width=\columnwidth]{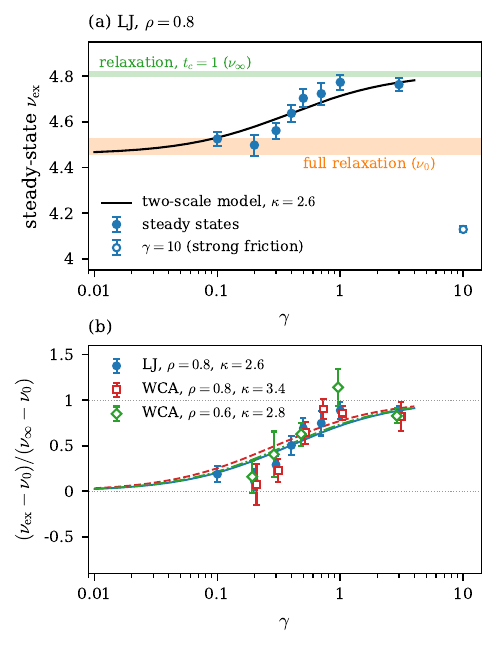}
\caption{(a) $\nuex$ deduced from the steady state versus $\gamma$, LJ at $\rho = 0.8$, $\Delta = 0.3$. Bands: the relaxation cut off at $t_c = 1$ ($\nu_\infty$) and the full relaxation ($\nu_0$). Line: the two-scale model, Eq.~\eqref{eq:twoscale}. The open point ($\gamma = 10$) is the strong-friction effect, not included in the fit. (b) The three liquids, with $\nuex$ normalized between $\nu_0$ and $\nu_\infty$; lines, the model with the $\kappa$ fitted to each.}
\label{fig:memory}
\end{figure}

We describe this by splitting the memory kernel into a fast, collisional part and a slow part, $M = M_r + M_l$, and assuming that the bath only damps the slow one, $M_\gamma(t) = M_r(t) + M_l(t)\,e^{-b\gamma t}$, with $b$ of order unity. The fast part lasts much less than $1/\gamma$ except for very strong friction, and the bath has no time to alter it. The rate seen by the steady state is the integral of the modified kernel~\cite{Mori1965,Zwanzig2001}. Since $\int M_r\,\dd t = \nu_\infty$ and $\int M_l\,\dd t = \nu_0-\nu_\infty$ (the slow part is negative: it slows down the exchange), if the slow part decays exponentially with time $\tau_l$,
\begin{equation}
\nuex(\gamma) = \nu_\infty - \frac{\nu_\infty-\nu_0}{1+\kappa\gamma},\qquad \kappa = b\,\tau_l .
\label{eq:twoscale}
\end{equation}
Both levels are measured in the relaxation; the only free parameter is $\kappa$. We fit the steady states with $\gamma\le3$ by minimizing a $\chi^2$ that lets $\nu_\infty$ and $\nu_0$ move within their errors (Table~\ref{tab:twoscale} and Fig.~\ref{fig:memory}).

\begin{table}
\caption{Fit of the two-scale model, Eq.~\eqref{eq:twoscale}. In parentheses, the $1\sigma$ interval of $\kappa$ and the probability $p$ of the $\chi^2$.}
\label{tab:twoscale}
\begin{ruledtabular}
\begin{tabular}{lcccc}
System & $\gamma$ range & $\kappa$ & $1/\kappa$ & $\chi^2$/dof ($p$) \\
\colrule
LJ, $\rho = 0.8$ & 0.1--3 & $2.6$ (2.0--3.3) & $0.39$ & $11.3/7$ (0.13) \\
WCA, $\rho = 0.8$ & 0.2--3 & $3.4$ (2.3--5.0) & $0.29$ & $13.3/5$ (0.02) \\
WCA, $\rho = 0.6$ & 0.2--3 & $2.8$ (1.6--4.7) & $0.36$ & $6.2/4$ (0.18) \\
\end{tabular}
\end{ruledtabular}
\end{table}

A single parameter describes the three liquids between $\gamma = 0.1$ and $3$. In WCA at $\rho = 0.8$ the $\chi^2$ is somewhat high; it comes mostly from $\gamma = 0.3$ ($-2.2\sigma$) and $0.7$ ($+1.8\sigma$), on either side of a rise somewhat steeper than that of the assumed exponential form. The crossover occurs at about the same place in the three liquids, $1/\kappa\approx0.3$--$0.4$, with and without attraction and at two densities: for $\gamma\lesssim0.3$ the steady state sees a good part of the tail, and for $\gamma\gtrsim1$ almost none. Leaving $\nu_\infty$ free, the LJ fit gives $4.84\pm0.04$, equal to the $t_c = 1$ cutoff ($4.81$) and far from $t_c = 0.8$ ($4.91$) or $1.5$ ($4.66$): identifying the collisional part with $t_c\approx1$ is what the data require. The fit is also robust to the sign dependence of the tail: with the linear-response estimate $\nu_0 = 4.42\pm0.04$ it gives $\kappa = 3.4$ (2.6--4.3), with $\chi^2 = 9.2/7$.

The separation of scales is essential. Models that cut off the whole memory, including the fast part, describe the data with a weak bath but not for $\gamma\gtrsim1$. With the relaxation cut off by an exponential, $\nu(\gamma) = [2\int_0^\infty\varphi(t)\,e^{-a\gamma t}\,\dd t]^{-1}$, a fit with $\gamma\le0.5$ gives $a = 0.31$ in LJ, and with the whole kernel cut off, $\nu(\gamma) = \hat M(b\gamma)$ with $\hat M(z) = [1/\hat\varphi(z)-z]/2$, $b = 0.57$ for $\gamma\le1$; but for $\gamma = 3$ they predict $5.36$ and $5.08$, versus $4.76\pm0.03$ measured. The data remain at the collisional value: the bath erases the slow memory, but not the collisions, as long as $\gamma\lesssim3$.

\section{Discussion}

The result of Ivlev and co-workers is exact for the isolated system, and we confirm it in a three-dimensional liquid. But any experimental realization has a medium, and the medium changes the temperature partition through an exact mechanism: a common bath, seen from the pseudomass system, is two baths at different temperatures. The correction is not small in general (35\% for $\gamma = 10$), and it is measurable even for weak friction. In complex plasmas the size of the correction is set by the ratio of the damping rate due to the neutral gas to the interspecies exchange rate: it is small in the low-pressure experiments that confirmed Ivlev's prediction, as assumed in Ref.~\cite{Ivlev2015}, but it should become appreciable as the gas pressure, and with it the damping, increases. In overdamped colloidal suspensions the ratio would be far from Ivlev's. Our model gives the correction in terms of a single measurable parameter, and the sum rule~\eqref{eq:sum} offers an exact quality check, useful for any simulation or experiment of this kind.

The interspecies exchange rate, $\nuex$, plays in the liquid the role that the oscillation frequency of the pair plays in the two-particle problem of Vaulina and co-workers~\cite{Vaulina2015,Vaulina2017}. Its dependence on $\Delta$ has an exact kinematic part, $1-\Delta^2$, which is the only one left without attraction, and another part from the attraction that does not depend on density in the liquid. An Enskog theory for the pseudomass mixture~\cite{Garzo2021} should reproduce the former, and is a natural next step.

The memory of the exchange is, in our view, the most interesting result. In strongly coupled plasmas, different ways of measuring interspecies temperature relaxation have been observed to give different rates, and dynamic correlations are known to be important~\cite{Silvestri2021,Welch2025}. In our system the nonreciprocity creates a nonequilibrium steady state whose temperature ratio directly measures the effective rate, and this allows us to compare free relaxation with a steady state whose bath can be weakened at will. The result is that the bath does not merely add its term to the temperature dynamics: it erases the slow part of the memory of the exchange, but not the collisional one. With this single idea, a two-scale model with one parameter describes the three liquids studied, and the crossover between the two regimes occurs at $\gamma\approx0.3$--0.4 in all of them. The model is phenomenological: the splitting of the kernel into two parts and the exponential form of the slow one are assumptions, and the data only fix the product $\kappa = b\tau_l$. Separating the two factors requires measuring the memory kernel with a bath, for example with relaxations at $\gamma>0$; and a unified description of the memory with a weak bath and of the drop with a strong bath remains to be built. A measurement of $\nuex$ from equilibrium fluctuations (Green-Kubo) would be a third route, but with the system sizes we have used it would require of order $10^9$ steps to resolve the tail. In plasmas, Welch and co-workers~\cite{Welch2025} find that Green-Kubo rates systematically exceed those obtained by imposing a temperature difference; they needed much longer simulations and fitted the correlation to an exponential in order to integrate it, a procedure that, in light of our results, leaves out precisely a slow tail.

In summary, friction with the medium changes the temperature partition of a nonreciprocal mixture through an exact mechanism, a two-temperature model with a single parameter describes it, and the interspecies exchange rate that controls it has a dependence on the nonreciprocity that separates the kinematics of the pseudomasses from the contribution of the attraction. The steady state with a bath, moreover, makes it possible to measure the memory of energy exchange in a dense liquid, something that free relaxation alone does not resolve. Open questions include the pair structure, which should order at the temperatures $T_A$, $T_B$, and $\tl T$; the stochastic thermodynamics of the heat that each species exchanges with the bath; and potentials whose nonreciprocity depends on distance, more realistic for complex plasmas.

\begin{acknowledgments}
The author acknowledges the use of the computational resources of the Centro de Supercomputación de Galicia (CESGA) and thanks CESGA for its technical support.
\end{acknowledgments}


% Empty: references are inline in the .tex (thebibliography).


\begin{thebibliography}{99}

\bibitem{Schweigert1996} V.~A. Schweigert, I.~V. Schweigert, A.~Melzer, A.~Homann, and A.~Piel, Alignment and instability of dust crystals in plasmas, \href{https://doi.org/10.1103/PhysRevE.54.4155}{Phys. Rev. E \textbf{54}, 4155 (1996)}.

\bibitem{Fortov2005} V.~E. Fortov, A.~V. Ivlev, S.~A. Khrapak, A.~G. Khrapak, and G.~E. Morfill, Complex (dusty) plasmas: Current status, open issues, perspectives, Phys. Rep. \textbf{421}, 1 (2005).

\bibitem{MorfillIvlev2009} G.~E. Morfill and A.~V. Ivlev, Complex plasmas: An interdisciplinary research field, \href{https://doi.org/10.1103/RevModPhys.81.1353}{Rev. Mod. Phys. \textbf{81}, 1353 (2009)}.

\bibitem{Dzubiella2003} J.~Dzubiella, H.~L\"owen, and C.~N. Likos, Depletion forces in nonequilibrium, \href{https://doi.org/10.1103/PhysRevLett.91.248301}{Phys. Rev. Lett. \textbf{91}, 248301 (2003)}.

\bibitem{Hayashi2006} K.~Hayashi and S.-i. Sasa, The law of action and reaction for the effective force in a non-equilibrium colloidal system, \href{https://doi.org/10.1088/0953-8984/18/10/008}{J. Phys.: Condens. Matter \textbf{18}, 2825 (2006)}.

\bibitem{Soto2014} R.~Soto and R.~Golestanian, Self-assembly of catalytically active colloidal molecules: Tailoring activity through surface chemistry, Phys. Rev. Lett. \textbf{112}, 068301 (2014).

\bibitem{AgudoCanalejo2019} J.~Agudo-Canalejo and R.~Golestanian, Active phase separation in mixtures of chemically interacting particles, \href{https://doi.org/10.1103/PhysRevLett.123.018101}{Phys. Rev. Lett. \textbf{123}, 018101 (2019)}.

\bibitem{Ivlev2015} A.~V. Ivlev, J.~Bartnick, M.~Heinen, C.-R. Du, V.~Nosenko, and H.~L\"owen, Statistical mechanics where Newton's third law is broken, \href{https://doi.org/10.1103/PhysRevX.5.011035}{Phys. Rev. X \textbf{5}, 011035 (2015)}.

\bibitem{Fruchart2025} M.~Fruchart and V.~Vitelli, Nonreciprocal many-body physics, arXiv:2602.11111 (2026).

\bibitem{Fruchart2021} M.~Fruchart, R.~Hanai, P.~B. Littlewood, and V.~Vitelli, Non-reciprocal phase transitions, \href{https://doi.org/10.1038/s41586-021-03375-9}{Nature (London) \textbf{592}, 363 (2021)}.

\bibitem{Saha2020} S.~Saha, J.~Agudo-Canalejo, and R.~Golestanian, Scalar active mixtures: The nonreciprocal Cahn-Hilliard model, \href{https://doi.org/10.1103/PhysRevX.10.041009}{Phys. Rev. X \textbf{10}, 041009 (2020)}.

\bibitem{You2020} Z.~You, A.~Baskaran, and M.~C. Marchetti, Nonreciprocity as a generic route to traveling states, \href{https://doi.org/10.1073/pnas.2010318117}{Proc. Natl. Acad. Sci. USA \textbf{117}, 19767 (2020)}.

\bibitem{Brauns2024} F.~Brauns and M.~C. Marchetti, Nonreciprocal pattern formation of conserved fields, \href{https://doi.org/10.1103/PhysRevX.14.021014}{Phys. Rev. X \textbf{14}, 021014 (2024)}.

\bibitem{Dinelli2023} A.~Dinelli, J.~O'Byrne, A.~Curatolo, Y.~Zhao, P.~Sollich, and J.~Tailleur, Non-reciprocity across scales in active mixtures, \href{https://doi.org/10.1038/s41467-023-42713-5}{Nat. Commun. \textbf{14} (2023)}.

\bibitem{LoosKlapp2020} S.~A.~M. Loos and S.~H.~L. Klapp, Irreversibility, heat and information flows induced by non-reciprocal interactions, New J. Phys. \textbf{22}, 123051 (2020).

\bibitem{Loos2023} S.~A.~M. Loos, S.~Arabha, A.~Rajabpour, A.~Hassanali, and \'E.~Rold\'an, Nonreciprocal forces enable cold-to-hot heat transfer between nanoparticles, Sci. Rep. \textbf{13}, 4517 (2023).

\bibitem{Kryuchkov2018} N.~P. Kryuchkov, A.~V. Ivlev, and S.~O. Yurchenko, Dissipative phase transitions in systems with nonreciprocal effective interactions, Soft Matter \textbf{14}, 9720 (2018).

\bibitem{Lin2018} Y.-F. Lin, A.~V. Ivlev, H.~L\"owen, L.~Hong, and C.-R. Du, Structure and dynamics of a glass-forming binary complex plasma with non-reciprocal interaction, EPL \textbf{123}, 35001 (2018).

\bibitem{Du2019} C.-R. Du, V.~Nosenko, H.~M. Thomas, Y.-F. Lin, G.~E. Morfill, and A.~V. Ivlev, Slow dynamics in a quasi-two-dimensional binary complex plasma, Phys. Rev. Lett. \textbf{123}, 185002 (2019).

\bibitem{Vaulina2015} O.~S. Vaulina, I.~I. Lisina, and E.~A. Lisin, Kinetic energy in a system of particles with a nonreciprocal interaction, EPL \textbf{111}, 50003 (2015).

\bibitem{Vaulina2017} O.~S. Vaulina, Processes of energy exchange in systems of nonidentical particles with inhomogeneous sources of heat, J. Exp. Theor. Phys. \textbf{124}, 839 (2017).

\bibitem{Silvestri2021} L.~G. Silvestri, R.~T. Sprenkle, S.~D. Bergeson, and M.~S. Murillo, Relaxation of strongly coupled binary ionic mixtures in the coupled mode regime, Phys. Plasmas \textbf{28}, 062302 (2021).

\bibitem{Welch2025} J.~C. Welch III, L.~Jose, T.~D. Tharp, and S.~D. Baalrud, Molecular dynamics simulations of temperature relaxation in non-neutral plasmas relevant to antimatter experiments, arXiv:2511.08849 (2025).

\bibitem{Grosberg2015} A.~Y. Grosberg and J.-F. Joanny, Nonequilibrium statistical mechanics of mixtures of particles in contact with different thermostats, \href{https://doi.org/10.1103/PhysRevE.92.032118}{Phys. Rev. E \textbf{92}, 032118 (2015)}.

\bibitem{Weber2016} S.~N. Weber, C.~A. Weber, and E.~Frey, Binary mixtures of particles with different diffusivities demix, \href{https://doi.org/10.1103/PhysRevLett.116.058301}{Phys. Rev. Lett. \textbf{116}, 058301 (2016)}.

\bibitem{Smrek2017} J.~Smrek and K.~Kremer, Small activity differences drive phase separation in active-passive polymer mixtures, \href{https://doi.org/10.1103/PhysRevLett.118.098002}{Phys. Rev. Lett. \textbf{118}, 098002 (2017)}.

\bibitem{Ilker2020} E.~Ilker and J.-F. Joanny, Phase separation and nucleation in mixtures of particles with different temperatures, \href{https://doi.org/10.1103/PhysRevResearch.2.023200}{Phys. Rev. Res. \textbf{2}, 023200 (2020)}.

\bibitem{WCA1971} J.~D. Weeks, D.~Chandler, and H.~C. Andersen, Role of repulsive forces in determining the equilibrium structure of simple liquids, J. Chem. Phys. \textbf{54}, 5237 (1971).

\bibitem{Johnson1993} J.~K. Johnson, J.~A. Zollweg, and K.~E. Gubbins, The Lennard-Jones equation of state revisited, \href{https://doi.org/10.1080/00268979300100411}{Mol. Phys. \textbf{78}, 591 (1993)}.

\bibitem{Leimkuhler2013} B.~Leimkuhler and C.~Matthews, Rational construction of stochastic numerical methods for molecular sampling, Appl. Math. Res. Express \textbf{2013}, 34 (2013).

\bibitem{AllenTildesley2017} M.~P. Allen and D.~J. Tildesley, \emph{Computer Simulation of Liquids}, 2nd ed. (Oxford University Press, Oxford, 2017).

\bibitem{Flyvbjerg1989} H.~Flyvbjerg and H.~G. Petersen, Error estimates on averages of correlated data, \href{https://doi.org/10.1063/1.457480}{J. Chem. Phys. \textbf{91}, 461 (1989)}.

\bibitem{ReyData2026} C.~Rey, Data and code for ``Friction changes the temperature partition in a liquid with nonreciprocal forces and reveals the memory of interspecies energy exchange'', Zenodo (2026), \href{https://doi.org/10.5281/zenodo.24925869}{doi:10.5281/zenodo.24925869}.

\bibitem{Rey1998} C.~Rey, J.~Garc\'{\i}a-Rodeja, L.~J. Gallego, and M.~J. Grimson, Influence of the softness of the repulsive core interaction on cluster melting, \href{https://doi.org/10.1103/PhysRevE.57.4420}{Phys. Rev. E \textbf{57}, 4420 (1998)}.

\bibitem{Mori1965} H.~Mori, Transport, collective motion, and Brownian motion, Prog. Theor. Phys. \textbf{33}, 423 (1965).

\bibitem{Zwanzig2001} R.~Zwanzig, \emph{Nonequilibrium Statistical Mechanics} (Oxford University Press, Oxford, 2001).

\bibitem{Garzo2021} R.~G\'omez Gonz\'alez, N.~Khalil, and V.~Garz\'o, Mpemba-like effect in driven binary mixtures, Phys. Fluids \textbf{33}, 053301 (2021).

\end{thebibliography}
\end{document}